\documentclass{egpubl}
\usepackage{eurovis2027}
\usepackage{booktabs}
\SpecialIssuePaper         % uncomment for final version of Computer Graphics Forum, special issue
\CGFccby
\usepackage[T1]{fontenc}
\usepackage{dfadobe}  

\usepackage{cite}  % comment out for biblatex with backend=biber
\BibtexOrBiblatex
\electronicVersion
\PrintedOrElectronic
\ifpdf \usepackage[pdftex]{graphicx} \pdfcompresslevel=9
\else \usepackage[dvips]{graphicx} \fi

\usepackage{egweblnk}
\usepackage{amsmath}
\usepackage{booktabs}
\preprint
\makeatletter
\def\ps@titlepage{\let\@mkboth\@gobbletwo
 \def\@oddhead{\small Preprint}%
 \def\@oddfoot{}%
 \let\@evenhead\@oddhead
 \let\@evenfoot\@oddfoot}
\copyrightTextRunPag{}
\makeatother

\makeatletter
\def\@oddhead{\small\hfill\itshape\@shortauthor\ / \@shorttitle\hfill\upshape\thepage}
\def\@evenhead{\small\upshape\thepage\hfill\itshape\@shortauthor\ / \@shorttitle\hfill}
\def\@oddfoot{}
\def\@evenfoot{}
\makeatother

\title[UNTRACE]%
      {UNTRACE: Visual Analytics of Uncertainty Dynamics in LLM Reasoning Traces}

\author[B. \.{I}lgen]
{\parbox{\textwidth}{\centering B. \.{I}lgen\orcid{0000-0001-5725-0850}}
\\
{\parbox{\textwidth}{\centering Centre for Artificial Intelligence in Public Health Research (ZKI-PH),\\ Robert Koch Institute, Berlin, Germany}}
}

\begin{document}
\teaser{
  \centering
  \includegraphics[width=0.87\linewidth]{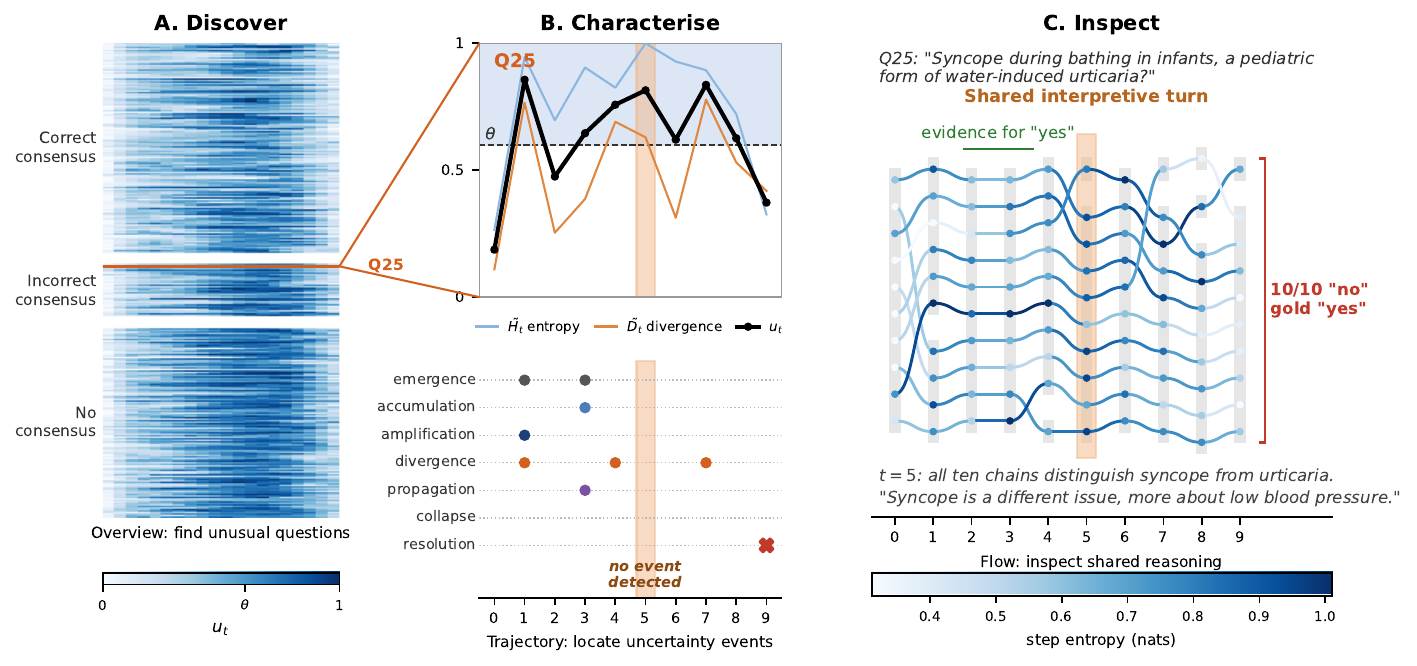}
  \caption{UNTRACE supports a three-step analysis of incorrect consensus across 500 PubMedQA questions (R1-Distill-Qwen-7B).
(A)~\emph{Discover}: identify patterns in the composite uncertainty indicator $u_t$ across consensus outcomes and select Q25.
(B)~\emph{Characterise}: track Q25's trajectory and detected dynamics; the red cross marks resolution into incorrect consensus.
(C)~\emph{Inspect}: follow the ten aligned chains. At $t=5$, all chains distinguish syncope from urticaria and then converge on ``no'', although no uncertainty event is detected at this step.}
  \label{fig:teaser}
}

\maketitle

\hypersetup{
  pdftitle={UNTRACE: Visual Analytics of Uncertainty Dynamics in LLM Reasoning Traces},
  pdfsubject={Preprint},
  pdfkeywords={Visual Analytics, Uncertainty Dynamics, Large Language Models, Reasoning Traces}
}
%-------------------------------------------------------------------------
\begin{abstract}
 Large language models (LLMs) increasingly support decision-making in domains where transparency and reliability are critical. Existing approaches primarily characterise uncertainty at the output level or within individual traces, offering limited insight into how uncertainty evolves within and across multiple reasoning chains. This paper presents UNTRACE, a visual analytics framework for investigating uncertainty dynamics in generated reasoning traces. For each question, UNTRACE samples multiple reasoning chains, segments them into steps, and aligns semantically related steps across chains, combining token entropy and cross-chain semantic divergence to characterise step-level predictive uncertainty and semantic variability. It introduces a conceptual model of seven dynamics (emergence, accumulation, amplification, divergence, propagation, collapse, and resolution) and operationalises them as detectable patterns. Coordinated overview, trajectory, and flow views enable analysts to identify questions with unusual uncertainty dynamics, locate divergence, and relate elevated uncertainty to final-answer agreement and correctness. We evaluate UNTRACE through quantitative analysis of 500 biomedical questions across three open-weight reasoning models from two model families, including tests of pre-specified hypotheses and complementary case studies. In two of the three models, incorrect consensus was associated with a higher proportion of elevated-uncertainty positions along aligned reasoning trajectories than correct consensus. UNTRACE enables analysts to investigate uncertainty dynamics that may remain obscured by output-level assessments, even when reasoning chains agree on a final answer.
%-------------------------------------------------------------------------
%  ACM CCS 1998
%  (see https://www.acm.org/publications/computing-classification-system/1998)
% \begin{classification} % according to https://www.acm.org/publications/computing-classification-system/1998
% \CCScat{Computer Graphics}{I.3.3}{Picture/Image Generation}{Line and curve generation}
% \end{classification}
%-------------------------------------------------------------------------
%  ACM CCS 2012
 
%The tool at \url{http://dl.acm.org/ccs.cfm} can be used to generate
% CCS codes.
%Example:

\end{abstract}  
%-------------------------------------------------------------------------
\section{Introduction}

Large language models (LLMs) are increasingly used to answer questions in clinical and public health settings, where an incorrect answer can have real consequences~\cite{singhal2023large, singhal2025toward}. Existing work on LLM uncertainty has focused primarily on output confidence, calibration, and hallucination detection~\cite{10.1145/3711896.3736569, 10.1145/3744238, 10.1162/COLI.a.16, ALANSARI2026100970}. These approaches measure prediction reliability but offer limited insight into how uncertainty develops during multi-step reasoning. This limitation matters in tasks such as evidence synthesis and biomedical question answering, where a confident but incorrect response may go unnoticed. Addressing this gap requires characterising how uncertainty evolves within and across reasoning chains, and testing whether inter-chain agreement~\cite{wang2023self} reliably indicates answer correctness.

Reasoning-capable LLMs generate multi-step reasoning traces in which intermediate conclusions are formed, revised, reinforced, or abandoned before a final answer is reached~\cite{chen2026chain, lee-hockenmaier-2025-evaluating}. In such traces, uncertainty is not merely a property of the final output but may vary across reasoning steps: small ambiguities may accumulate, conflicting evidence may amplify uncertainty, and alternative reasoning paths may diverge before converging~\cite{zhao-etal-2025-uncertainty, zhang-zhang-2025-cot, liu2026diagnosingmultistepreasoningfailures}. However, how uncertainty emerges and propagates across generated reasoning trajectories remains insufficiently understood.

We argue that uncertainty should be analysed as a dynamic characteristic of generated reasoning rather than solely as a property of outputs. This perspective raises questions that output-level measures alone cannot adequately address: Where does uncertainty first emerge? How does it accumulate, amplify, or persist across reasoning steps? When do alternative reasoning paths diverge or converge? And how do these dynamics relate to final-answer agreement and correctness? Analysing these dynamics is challenging because reasoning chains vary in length, semantic content, and uncertainty profiles. Aggregate statistics can obscure localised transitions and the relationships between alternative reasoning paths. Visual analytics offers a means to examine these relationships across multiple levels of detail, linking population-level patterns to individual reasoning trajectories~\cite{SHNEIDERMAN2003364, keim2008visual}.

To address these questions, this paper introduces a conceptual model of uncertainty dynamics in generated reasoning traces. Rather than categorising sources of uncertainty~\cite{gillmann2023taxonomy}, the model characterises how uncertainty evolves within and across reasoning trajectories through seven dynamics: emergence, accumulation, amplification, divergence, propagation, collapse, and resolution. These dynamics are operationalised as detectable patterns in step-level uncertainty signals, enabling systematic and interactive analysis.

UNTRACE builds on this model as a visual analytics framework for comparing uncertainty dynamics across sampled reasoning chains. Coordinated views enable analysts to identify where reasoning trajectories diverge, examine periods of elevated uncertainty, and relate these patterns to final-answer agreement and correctness. In a quantitative evaluation using three open-weight reasoning models on biomedical question-answering tasks, incorrect consensus was associated with a larger fraction of elevated-uncertainty positions than correct consensus in two of the three models. The main contributions are:

\begin{itemize}
\item A conceptual model of seven uncertainty dynamics in generated reasoning traces, operationalised as detectable patterns over step-level entropy and cross-chain divergence.
\item A visual analytics framework with coordinated overview, trajectory, and flow views for locating divergence, characterising elevated uncertainty, and tracing how chains reach consensus.
\item A quantitative evaluation on 500 held-out PubMedQA questions with three open-weight reasoning models, comprising a pre-specified subset of 200 and a replication on 300 further questions, complemented by case studies revealing reasoning dynamics that final-answer agreement alone does not capture, such as a shared interpretive turn leading to incorrect consensus.
\end{itemize}
%-------------------------------------------------------------------------
\section{Related Work}

\subsection{Uncertainty Estimation in LLMs}
Uncertainty in LLMs can be estimated using measures derived from token probabilities, verbalised confidence, or consistency across sampled responses~\cite{kadavath2022, ICLR2024_6733cf15, HE2026104057}. Semantic entropy provides an effective signal for hallucination detection by grouping sampled answers based on shared meaning rather than surface similarity~\cite{farquhar2024detecting}. Most of these methods assess the final response. Recent work has started to examine uncertainty within reasoning traces: Grünefeld et al.~\cite{grunefeld2026} derive trace-level uncertainty profiles and relate them to answer correctness, while Zhu et al.~\cite{zhu-etal-2026-dissecting} identify localised entropy spikes at failure onsets and investigate the recoverability of reasoning failures through alternative continuations from shared intermediate states. These studies primarily characterise uncertainty along individual trajectories or examine local alternatives from a shared prefix, leaving open how uncertainty unfolds across independently sampled reasoning paths. In contrast, UNTRACE aligns independently sampled reasoning chains at the step level and distinguishes within-chain token-level uncertainty from cross-chain semantic divergence. This makes it possible to characterise uncertainty dynamics as they unfold across reasoning trajectories, including those that converge on incorrect answers.

\subsection{Reasoning Traces and Interpretability}
Chain-of-thought prompting elicits intermediate steps before a final answer~\cite{NEURIPS2022_9d560961}, while self-consistency aggregates answers across sampled reasoning paths~\cite{wang2023self} and tree-of-thought methods enable structured exploration of alternative branches~\cite{NEURIPS2023_271db992}. These approaches primarily aim to improve reasoning performance rather than characterise uncertainty dynamics across alternative reasoning paths. ReasoningFlow~\cite{lee-etal-2026-reasoningflow} represents reasoning discourse as a graph that captures backtracking and self-correction. While ReasoningFlow focuses on the structure of reasoning discourse, UNTRACE examines how uncertainty evolves within and across reasoning trajectories. Generated traces, however, are not necessarily faithful accounts of the underlying computation~\cite{turpin2023language, jacovi-goldberg-2020-towards}. UNTRACE therefore treats them as observable model outputs rather than direct records of internal computation.

\subsection{Visual Analytics of Reasoning and Uncertainty}

Uncertainty visualisation has a long history in data analysis and model prediction~\cite{bonneau2014overview, padilla2021uncertainty}. For LLM reasoning, Landscape of 
Thoughts~\cite{zhou2026landscape} projects reasoning trajectories into a space defined by candidate answers, while ReasonDiag~\cite{chen2026chain} visualises step-level errors, their propagation, and premise dependencies. ReTrace~\cite{felder2026retrace} structures individual 
reasoning traces using a reasoning taxonomy and visualises them to support comprehension. Prior work~\cite{ilgen2026visualizing} outlined conceptual challenges in reasoning visualisation. Whereas existing approaches focus on trajectories in an answer space, the propagation of identified errors, or the structural organisation of individual traces, UNTRACE 
focuses on the evolution of uncertainty across aligned steps of multiple reasoning chains. By jointly visualising within-chain uncertainty and cross-chain semantic divergence, it enables analysts to examine whether uncertainty is shared across chains, where reasoning paths diverge or converge, and whether final-answer agreement coincides with correctness.

\section{A Conceptual Model of Uncertainty Dynamics}\label{sec3}

    We model uncertainty not as a property of a final answer but as a signal that evolves along a reasoning trace. This section defines the observable units of analysis and the dynamics we characterise over them.

  \subsection{Reasoning Traces and Step-Level Signals}

    For a question $q$, we sample $M$ reasoning chains $\{C_1,\dots,C_M\}$, where $C_m = (r_{m,1},\dots,r_{m,n_m})$ is an ordered sequence of generated reasoning steps and $n_m$ may differ across chains. We emphasise that these are generated reasoning traces, not direct observations of the model's internal inference. We align semantically related steps across chains while preserving their within-chain order, yielding aligned positions $t=1,\dots,T$. Let $\mathcal{A}_t$ denote the set of chains with a step assigned to position $t$, and let $r^{*}_{m,t}$ denote the corresponding step of chain $m$. At each aligned position, we compute two complementary signals:

\begin{itemize}
  \item \textbf{Token-level uncertainty} $H_t$: the entropy of the model's next-token predictive distribution, averaged over the tokens of each aligned step and then over the chains in $\mathcal{A}_t$. \item \textbf{Cross-chain divergence} $D_t$: the mean pairwise cosine
  distance between embeddings of the aligned steps. We additionally report the number of semantic clusters $K_t$ as a complementary descriptor of cross-chain variation.
\end{itemize}

Let $h_{m,t}$ denote the mean token entropy of $r^{*}_{m,t}$, and let
$\mathbf{e}_{m,t}$ denote its embedding. Then
\[
H_t = \frac{1}{|\mathcal{A}_t|} \sum_{m \in \mathcal{A}_t} h_{m,t},
\]
and, for $|\mathcal{A}_t| \geq 2$,
\[
D_t = \frac{2}{|\mathcal{A}_t|(|\mathcal{A}_t|-1)}
\sum_{\substack{m < m' \\ m,m' \in \mathcal{A}_t}}
\left[ 1 - \cos(\mathbf{e}_{m,t}, \mathbf{e}_{m',t}) \right].
\]
Positions with $|\mathcal{A}_t| < 2$ provide no basis for comparison and are marked as having insufficient support rather than zero divergence.

    The two signals capture distinct aspects of reasoning behaviour: predictive uncertainty within generated steps and semantic variability across sampled trajectories. We therefore keep $H_t$ and $D_t$ available as separate measures for visual analysis. For event detection, we additionally define a composite instability indicator
\[
u_t = \alpha \widetilde{H}_t + (1-\alpha)\widetilde{D}_t,
\qquad \alpha \in [0,1],
\]
   where $\widetilde{H}_t$ and $\widetilde{D}_t$ are scaled between the 5th and 95th percentiles of each signal across all questions of a model and clipped to $[0,1]$. Values of $u_t$ are therefore comparable across questions of the same model, but $u_t$ remains a relative indicator rather than a calibrated estimate of uncertainty.

    For adjacent valid positions, we define $\Delta u_t = u_t - u_{t-1}$ for $t \geq 2$. In the following definitions, $\theta$ denotes a relative elevation threshold, $\delta$ a jump threshold, and $w$ a window length measured in aligned positions.

\subsection{Uncertainty Dynamics}

We define seven operational patterns over the composite indicator $u_t$,
the cross-chain divergence $D_t$, the semantic cluster count $K_t$, and
agreement among final answers $\{a_1,\dots,a_M\}$. These patterns describe
observable variation across aligned positions in generated reasoning traces,
rather than latent inference mechanisms. Let $A=1$ if at least 80\% of the chains with an extractable answer give the same final answer, and $A=0$ otherwise; in our case studies, answers are categorical (yes, no, maybe), so agreement is determined by exact label match.
Comparisons between adjacent positions are evaluated over the same set of
chains.

\begin{description}
  \item[\textbf{Emergence.}] An upward threshold crossing,
  $u_{t-1}\leq\theta$ and $u_t>\theta$, marking entry into an elevated
  regime. A trace that begins above $\theta$ is marked as initially elevated.
  \item[\textbf{Accumulation.}] A net increase of $u_t$ over a window of at
  least $w$ positions in which no single change satisfies
  $\Delta u_t\geq\delta$. The indicator rises gradually, tolerating small
  fluctuations.
  \item[\textbf{Amplification.}] An abrupt upward change,
  $\Delta u_t\geq\delta$.
  \item[\textbf{Divergence.}] An increase in the semantic cluster count,
  $K_t>K_{t-1}$, accompanied by an increase in $D_t$. This indicates
  increased semantic fragmentation among the compared chains.
  \item[\textbf{Propagation.}] Following emergence or amplification at
  position $t$, the indicator remains above $\theta$ for at least $w$
  subsequent positions, and the chain-level entropy of the chains elevated at
  $t$ remains elevated. We use the term operationally for sustained
  elevation within the same chains, not for causal transmission between
  steps.
  \item[\textbf{Collapse.}] An abrupt downward change,
  $\Delta u_t\leq-\delta$, together with convergence from multiple clusters
  to one ($K_{t-1}>1$, $K_t=1$), while $A=0$. Local semantic convergence coexists with disagreement among final answers.
  \item[\textbf{Resolution.}] The final downward threshold crossing, $u_{t-1}>\theta$ and $u_t\leq\theta$, after which $u$ stays at or below $\theta$, with $A=1$. Agreement does not imply correctness; using gold labels, we further distinguish correct from incorrect resolution.
\end{description}

Accumulation and amplification distinguish gradual from abrupt increases.
Collapse combines an abrupt decrease and local convergence with final-answer
disagreement, whereas resolution combines a downward threshold crossing with
final-answer agreement. The patterns are not mutually exclusive and may
overlap or occur sequentially within the same set of traces.

\subsection{Potential Sources of Uncertainty}

Taxonomies of uncertainty in visual analytics distinguish sources of uncertainty by where they arise in the analysis process and note that uncertainty can propagate and accumulate across components~\cite{gillmann2023taxonomy}. We adapt this view to generated reasoning traces. The dynamics described above characterise observable patterns in generated reasoning traces rather than the underlying causes of uncertainty. Several factors may contribute to these patterns, including ambiguity in the input, limitations in the supplied evidence, and variability in reasoning paths.
Table~\ref{tab:sources} summarises potential associations between these
factors and the observed dynamics. These associations serve as hypotheses
for exploration in the case studies rather than established causal
relationships.

\begin{table}[h]
\centering
\caption{Potential sources of uncertainty and associated observable
dynamics. The associations are exploratory hypotheses rather than causal
claims.}
\label{tab:sources}
\begin{tabular}{p{0.16\linewidth}p{0.35\linewidth}p{0.36\linewidth}}
\toprule
Category & Potential source & Hypothesised dynamics \\
\midrule
Input & Prompt ambiguity or incomplete context & Emergence, divergence \\
Evidence & Missing, insufficient, or conflicting supplied evidence &
Accumulation, amplification, propagation \\
Reasoning & Alternative assumptions or conflicting intermediate claims &
Divergence, amplification, propagation \\
\bottomrule
\end{tabular}
\end{table}

Final-answer agreement and disagreement are treated as outcomes associated
with reasoning dynamics rather than as sources of uncertainty. Similarly,
ambiguity in interpreting traces and uncertainty indicators arises on the
analyst's side and is not directly captured by the computational signals.
Instead, it motivates the interactive visual representations described in
Section~\ref{sec5}.

\section{Computational Pipeline}\label{sec:pipeline}

UNTRACE turns a set of sampled reasoning chains into the step-level signals
and dynamics defined in Section~\ref{sec3}.

\paragraph*{Sampling.} For each question, we sample $M=10$ chains with
temperature $0.7$, nucleus sampling ($p=0.95$), and at most 2048 generated
tokens. In a second pass, we compute for every generated token the entropy
of the model's next-token distribution before temperature scaling and
truncation. The final answer of each chain is extracted from its concluding
text and mapped to \emph{yes}, \emph{no}, or \emph{maybe}; chains without
an extractable answer are excluded from agreement computations.

\paragraph*{Segmentation.} Each trace is split into steps at paragraph
boundaries. Fragments shorter than 20 characters are discarded, and each
step keeps the mean entropy of its tokens.

\paragraph*{Alignment.} Steps are embedded with a sentence encoder (all-MiniLM-L6-v2). The chain whose mean embedding is closest to all other chains serves as the reference, and every other chain is aligned to it with dynamic time warping over cosine distances between step embeddings. Each resulting aligned position groups semantically related steps across chains.

\paragraph*{Signals.} At each aligned position $t$, $H_t$ is the mean token entropy of the grouped steps, $D_t$ is their mean pairwise cosine distance, and $K_t$ is the number of distinct semantic clusters among them. Both $H_t$ and $D_t$ are normalised and combined into $u_t$ as described in
Section~\ref{sec3}. We use $\alpha = 0.5$. Clusters are obtained by average-linkage agglomerative clustering on cosine distance with a threshold of 0.35. When dynamic time warping assigns several steps of a chain to the same position, their embeddings are averaged and their entropies are combined with weights proportional to their token counts.

\paragraph*{Event detection.} The dynamics of Section~\ref{sec3} are detected as rules over $u_t$, $\widetilde{D}_t$, and $K_t$, using an elevation threshold $\theta=0.6$, a change threshold $\delta=0.25$, and a window of $w=3$ positions. Divergence additionally requires an increase in $K_t$
together with a rise of $\widetilde{D}_t$ by at least $\delta/2$.

\section{Visual Analytics Framework}\label{sec5}
\subsection{Analytic Tasks}\label{sec:tasks}
We derive four analytic tasks from the research questions posed in the introduction:
\begin{description}
  \item[T1] \emph{Locate uncertainty and divergence:} identify where uncertainty rises and where chains split into different lines of reasoning.
  \item[T2] \emph{Characterise elevation:} determine whether elevated uncertainty is driven by within-chain entropy, cross-chain semantic divergence, or both, and whether it is shared across chains or confined to a subset of chains.
  \item[T3] \emph{Trace consensus formation:} examine how chains arrive at a common answer, in particular an incorrect one.
  \item[T4] \emph{Select questions:} find questions with unusual uncertainty dynamics in a large set.
\end{description}
\subsection{Overview}
\begin{figure*}[t]
  \centering
  \includegraphics[width=\textwidth]{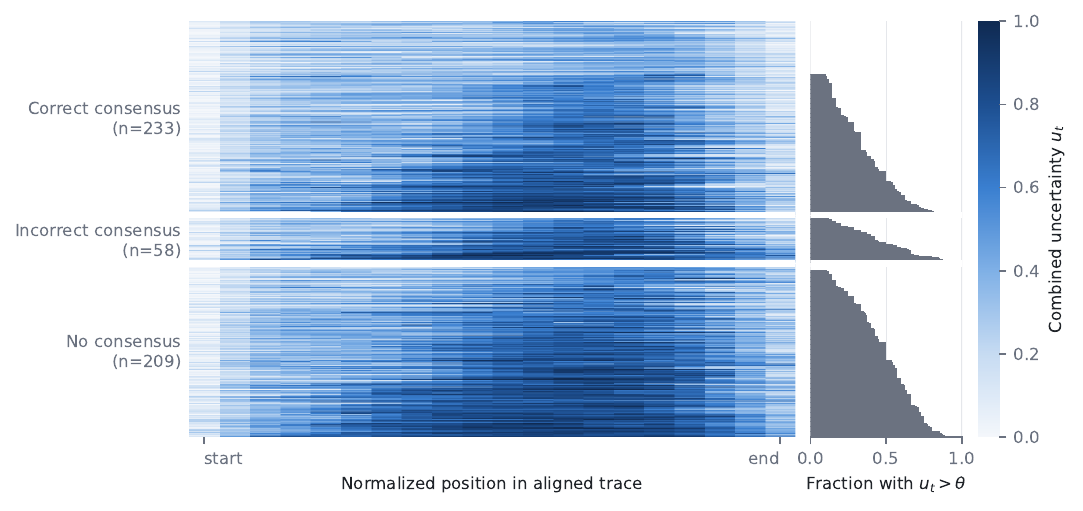}
 \caption{Overview of 500 questions (R1-Distill-Qwen-7B). Each row shows $u_t$ over normalised position, grouped by consensus outcome; bars show the fraction of positions with $u_t > \theta$.}
  \label{fig:overview}
\end{figure*}

The overview (Figure~\ref{fig:overview}) supports question selection (T4). Each row is one question, and colour encodes $u_t$ across normalised positions. Rows are grouped by outcome (correct consensus, incorrect consensus, no consensus), and a bar beside each row shows the fraction of positions above $\theta$. Analysts can spot questions with sustained elevation and open them in the trajectory and flow views.

\subsection{Trajectory View}
\label{sec:trajectory}

The trajectory view supports T1 and T2 by showing how uncertainty develops over the aligned steps of one question (Figure~\ref{fig:trajectory}). The upper panel plots the normalised step entropy $\tilde{H}_t$ and the normalised cross-chain divergence $\tilde{D}_t$, together with their combination $u_t$. Positions where $u_t$ exceeds the threshold $\theta$ are highlighted, which locates where uncertainty rises (T1). Bars below the curves show the number of semantic clusters $K$ at each position. Comparing the two signals at a highlighted position indicates whether elevation is driven by entropy, by divergence, or by both (T2). Swimlanes at the bottom mark the detected dynamics at their positions.

\subsection{Flow View}
\label{sec:flow}

The flow view supports T2 and T3 by showing how chains move between semantically similar reasoning states before they converge on an answer (Figure~\ref{fig:flow}). Each line represents one chain, and the horizontal axis follows the aligned step positions used for the signals in Section~\ref{sec:pipeline}. At each position, steps are grouped into semantic clusters based on their embeddings, and grey bands mark these clusters; the number of clusters $K$ is shown above each position. Line colour encodes the step entropy of the chain, normalised between the 5th and 95th percentile of the displayed chains. A strip at the top repeats the uncertainty signal $u_t$ with the threshold $\theta$, which links the flow view to the trajectory view. The final answers of the chains are summarised at the right end of the view.

The view separates two situations that appear similar in the trajectory view. When chains split into several clusters, elevated uncertainty reflects divergence between chains. When chains remain in a single cluster while entropy is high, uncertainty is shared: the chains follow the same reasoning step but are individually uncertain about it. Hovering over a line shows the step text, so that the content of a shared turn can be inspected directly.

\section{Quantitative Evaluation}\label{sec:evaluation}

\paragraph*{Setup.} For each of three open-weight reasoning models (DeepSeek-R1-Distill-Qwen-7B, Qwen3-8B, and DeepSeek-R1-Distill-Llama-8B), we sampled ten chains per question across 500 PubMedQA questions not used in the pilot, using NVIDIA L4 and A100 GPUs. Questions were 
grouped by final-answer agreement: \emph{correct consensus} and \emph{incorrect consensus} when at least 80\% of answered chains agreed on the same label, and \emph{no consensus} otherwise. The first and last aligned positions were excluded from all trace-level measures. We tested two hypotheses. H1 states that the gap $\widetilde{D}_t-\widetilde{H}_t$ is larger for correct than for incorrect consensus, and H2 that correct consensus spends less time above $\theta$. Both hypotheses and all thresholds were fixed based on the pilot analysis and documented in the project repository prior to the held-out evaluation.

\begin{figure*}[t]
  \centering
  \includegraphics[width=\linewidth]{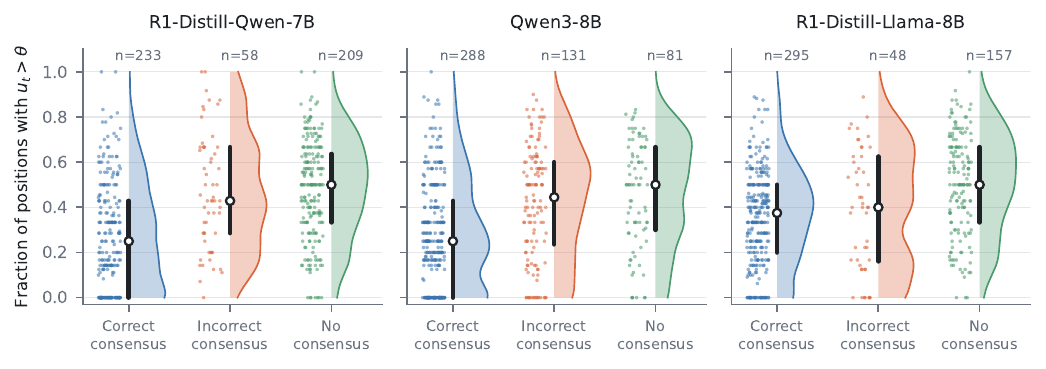}
  \caption{Fraction of interior aligned positions with $u_t$ above $\theta$ per question for all 500 questions. Dots show individual questions, half violins the distribution, white dots the median, and black bars the interquartile range.}
  \label{fig:time_above}
\end{figure*}

\paragraph*{Time in elevated uncertainty.}
We first evaluated the pre-specified hypotheses on questions 20--219 and then repeated the same tests, without changing any parameter, on 300 new questions (220--519).
Table~\ref{tab:tests} reports both subsets and their union.
For R1-Distill-Qwen-7B and Qwen3-8B, questions with incorrect consensus spent a larger fraction of positions above $\theta$ than questions with correct consensus in both subsets (Figure~\ref{fig:time_above}; $p<0.001$, $r$ between $-0.33$ and $-0.44$), so H2 replicated with nearly identical effect sizes. For R1-Distill-Llama-8B, the difference was small and not significant in either subset. For H1, the difference between normalised divergence and entropy was higher for correct than for incorrect consensus in Qwen3-8B and R1-Distill-Llama-8B in both subsets, whereas for R1-Distill-Qwen-7B it held only in the pre-specified subset. Effects were moderate and the groups overlapped considerably, so these measures characterise group-level tendencies rather than separating individual questions.

\begin{table*}[t]
\centering
\caption{Pre-specified tests per question subset. $n$: questions with correct / incorrect / no consensus.
Time above $\theta$: mean fraction of interior positions with $u_t>\theta$.
H2 tests whether this fraction is lower for correct than for incorrect consensus, and H1 whether $\widetilde{D}_t-\widetilde{H}_t$ is higher (one-sided Mann--Whitney U; $r$: rank-biserial correlation, correct vs.\ incorrect).}
\label{tab:tests}
\small
\begin{tabular}{llccccrrrr}
\toprule
 & & & \multicolumn{3}{c}{Time above $\theta$} & \multicolumn{2}{c}{H2} & \multicolumn{2}{c}{H1} \\
\cmidrule(lr){4-6}\cmidrule(lr){7-8}\cmidrule(lr){9-10}
Subset & Model & $n$ & Corr. & Incorr. & None & $p$ & $r$ & $p$ & $r$ \\
\midrule
200 & R1-Qwen-7B  & 85/24/91   & 0.26 & 0.47 & 0.49 & $<$0.001 & $-$0.44 & 0.002 & 0.38 \\
    & Qwen3-8B    & 115/57/28  & 0.27 & 0.43 & 0.49 & $<$0.001 & $-$0.33 & 0.012 & 0.21 \\
    & R1-Llama-8B & 115/21/64  & 0.35 & 0.44 & 0.50 & 0.073    & $-$0.20 & 0.026 & 0.27 \\
\midrule
300 & R1-Qwen-7B  & 148/34/118 & 0.28 & 0.47 & 0.48 & $<$0.001 & $-$0.43 & 0.295 & 0.06 \\
    & Qwen3-8B    & 173/74/53  & 0.28 & 0.41 & 0.44 & $<$0.001 & $-$0.35 & 0.001 & 0.24 \\
    & R1-Llama-8B & 180/27/93  & 0.35 & 0.35 & 0.51 & 0.417    & $-$0.03 & 0.017 & 0.25 \\
\midrule
500 & R1-Qwen-7B  & 233/58/209 & 0.27 & 0.47 & 0.48 & $<$0.001 & $-$0.43 & 0.015 & 0.18 \\
    & Qwen3-8B    & 288/131/81 & 0.27 & 0.42 & 0.46 & $<$0.001 & $-$0.34 & $<$0.001 & 0.23 \\
    & R1-Llama-8B & 295/48/157 & 0.35 & 0.39 & 0.51 & 0.149    & $-$0.09 & 0.002 & 0.25 \\
\bottomrule
\end{tabular}
\end{table*}

\paragraph*{Parameter sensitivity.}
We varied each parameter one at a time on all 500 questions ($\theta\in\{0.5,0.7\}$, $\alpha\in\{0.25,0.75\}$, $\delta\in\{0.15,0.35\}$, $w\in\{2,4\}$, agreement threshold $\in\{70\%,90\%\}$) and recomputed the H1 and H2 tests and the detected events (Table~\ref{tab:sens}). For R1-Distill-Qwen-7B and Qwen3-8B, the H2 difference was significant in all settings ($p<0.001$). For R1-Distill-Llama-8B, the difference was small and reached significance only for $\alpha=0.75$ and the 70\% agreement threshold. H1 held in all settings for Qwen3-8B and R1-Distill-Llama-8B, while for R1-Distill-Qwen-7B it was not significant when the agreement threshold was changed. $\delta$ and $w$ do not affect $u_t$ or the consensus groups and therefore leave both tests unchanged, but they shift detected events between amplification and accumulation. Event positions overlapped with the baseline with a mean Jaccard index between 0.61 and 0.99, and $\alpha$ had the largest effect. The clustering threshold and propagation were not varied, since both require recomputing embeddings or chain-level entropy.

\begin{table*}[t]
\centering
\caption{One-at-a-time sensitivity analysis on 500 questions. H2: rank-biserial $r$ for time above $\theta$ (correct vs.\ incorrect consensus); H1: $r$ for the gap $\widetilde{D}_t-\widetilde{H}_t$; J: mean per-question Jaccard overlap of detected events with the baseline. $^{*}$\,$p<0.05$ (one-sided Mann--Whitney, uncorrected).}
\label{tab:sens}
\small
\begin{tabular}{l ccc ccc ccc}
\toprule
 & \multicolumn{3}{c}{R1-Distill-Qwen-7B} & \multicolumn{3}{c}{Qwen3-8B} & \multicolumn{3}{c}{R1-Distill-Llama-8B} \\
\cmidrule(lr){2-4}\cmidrule(lr){5-7}\cmidrule(lr){8-10}
Setting & H2 & H1 & J & H2 & H1 & J & H2 & H1 & J \\
\midrule
Baseline & $-0.43^{*}$ & $0.18^{*}$ & 1.00 & $-0.34^{*}$ & $0.23^{*}$ & 1.00 & $-0.09$ & $0.25^{*}$ & 1.00 \\
$\theta=0.5$ & $-0.37^{*}$ & $0.18^{*}$ & 0.82 & $-0.31^{*}$ & $0.23^{*}$ & 0.77 & $-0.09$ & $0.25^{*}$ & 0.82 \\
$\theta=0.7$ & $-0.43^{*}$ & $0.18^{*}$ & 0.84 & $-0.33^{*}$ & $0.23^{*}$ & 0.80 & $-0.06$ & $0.25^{*}$ & 0.82 \\
$\alpha=0.25$ & $-0.36^{*}$ & $0.18^{*}$ & 0.69 & $-0.21^{*}$ & $0.23^{*}$ & 0.66 & $-0.01$ & $0.25^{*}$ & 0.71 \\
$\alpha=0.75$ & $-0.43^{*}$ & $0.18^{*}$ & 0.71 & $-0.39^{*}$ & $0.23^{*}$ & 0.61 & $-0.17^{*}$ & $0.25^{*}$ & 0.70 \\
$\delta=0.15$ & $-0.43^{*}$ & $0.18^{*}$ & 0.72 & $-0.34^{*}$ & $0.23^{*}$ & 0.70 & $-0.09$ & $0.25^{*}$ & 0.73 \\
$\delta=0.35$ & $-0.43^{*}$ & $0.18^{*}$ & 0.73 & $-0.34^{*}$ & $0.23^{*}$ & 0.75 & $-0.09$ & $0.25^{*}$ & 0.74 \\
$w=2$ & $-0.43^{*}$ & $0.18^{*}$ & 0.84 & $-0.34^{*}$ & $0.23^{*}$ & 0.82 & $-0.09$ & $0.25^{*}$ & 0.82 \\
$w=4$ & $-0.43^{*}$ & $0.18^{*}$ & 0.90 & $-0.34^{*}$ & $0.23^{*}$ & 0.89 & $-0.09$ & $0.25^{*}$ & 0.90 \\
Agreement 70\% & $-0.44^{*}$ & $0.10$ & 0.97 & $-0.34^{*}$ & $0.23^{*}$ & 0.99 & $-0.19^{*}$ & $0.23^{*}$ & 0.98 \\
Agreement 90\% & $-0.49^{*}$ & $0.14$ & 0.98 & $-0.31^{*}$ & $0.26^{*}$ & 0.99 & $-0.13$ & $0.21^{*}$ & 0.98 \\
\bottomrule
\end{tabular}
\end{table*}

\begin{figure*}[t]
  \centering
  \includegraphics[width=\linewidth]{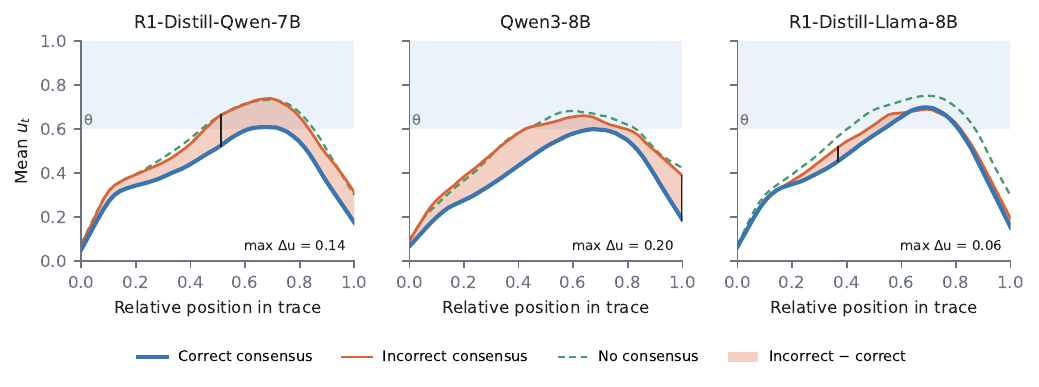}
    \caption{Mean composite indicator $u$ along the trace, resampled to a common relative position. The orange area shows the difference between incorrect and correct consensus, light blue marks values above $\theta$, and the vertical bar marks the maximum difference $\Delta u$.}
  \label{fig:profiles}
\end{figure*}

\paragraph*{Incorrect consensus can resemble disagreement.} The mean uncertainty
profiles (Figure~\ref{fig:profiles}) show a similar rise-and-fall shape for
all groups, which partly reflects the structure of the traces: early steps
restate the provided context and final steps state the answer. Within this shape, correct consensus remained consistently lower. For R1-Distill-Qwen-7B and Qwen3-8B, incorrect consensus closely followed the profile of questions without consensus, whereas for R1-Distill-Llama-8B it stayed close to correct consensus. For two of the three models, agreement on a final answer therefore did not imply that the underlying reasoning had stabilised.

\paragraph*{Which dynamics differ?} Comparing event rates between correct
and incorrect consensus (Holm-corrected within each model), propagation was
more frequent under incorrect consensus in all three models (0.034 vs.\
0.051, 0.028 vs.\ 0.071, 0.035 vs.\ 0.075 events per position), reaching
significance only for Qwen3-8B ($p_{\mathrm{Holm}} < 0.001$). Emergence
differed only for R1-Distill-Qwen-7B. Accumulation, amplification, and
divergence did not differ consistently. Collapse and resolution were
excluded because they are defined through answer agreement.

\section{Case Studies}\label{sec:cases}
We illustrate how the coordinated views support T1--T4 through an analytical workflow examining two questions answered by R1-Distill-Qwen-7B and selected from the overview (Figure~\ref{fig:overview}): Q156 (gold: no), on which the chains reach a correct consensus, and Q25 (gold: yes), on which all ten chains agree on the wrong answer. Both are taken from the held-out question set.

\begin{figure*}[t]
  \centering
  \includegraphics[width=0.81\textwidth]{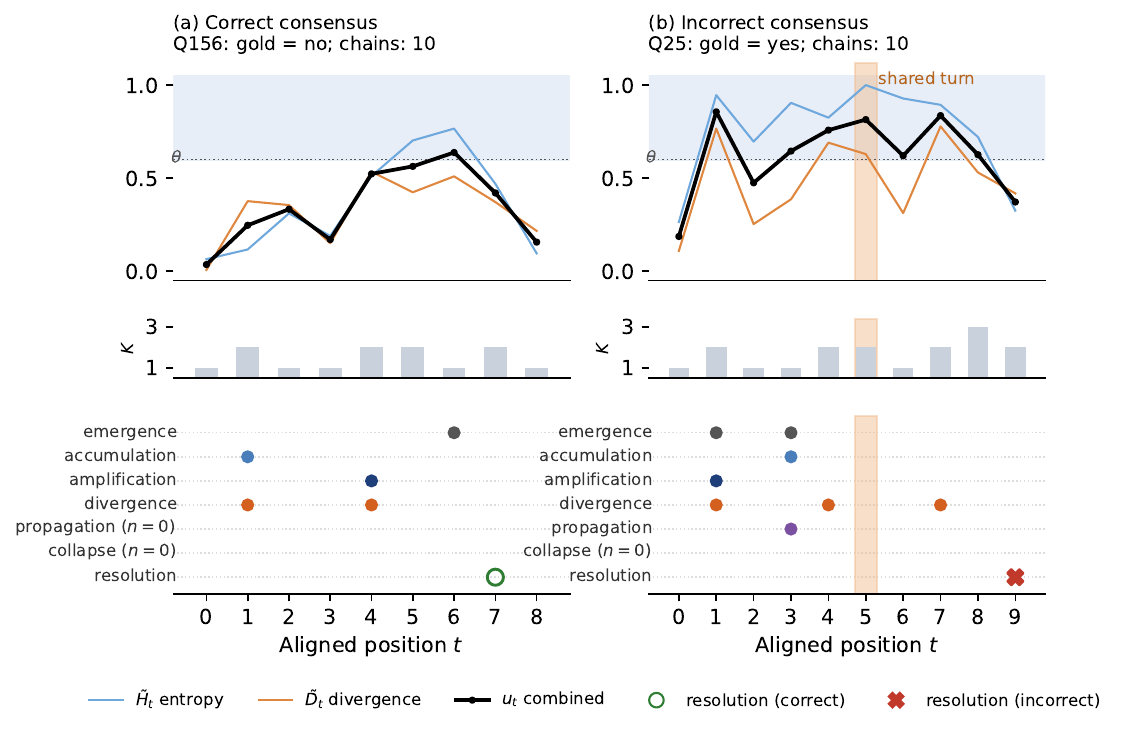}
  \caption{Trajectory view for (a) Q156, correct consensus, and (b) Q25, incorrect consensus. Lines show normalised entropy $\tilde{H}_t$, divergence $\tilde{D}_t$, and the combined signal $u_t$; the dashed line marks $\theta$. Bars show the number of semantic clusters $K_t$, and the
  swimlanes below mark detected dynamics. $n=0$ indicates that no events were detected for the corresponding dynamic. In Q25, elevation is driven mainly by entropy while divergence stays comparatively low.}
  \label{fig:trajectory}
\end{figure*}

\paragraph*{Where uncertainty rises.}
The trajectory view (Figure~\ref{fig:trajectory}) shows that in Q156, $u_t$ stays below $\theta$ while the chains summarise the study and rises only briefly during interpretation. In Q25, $u_t$ remains above $\theta$ for most aligned positions. The elevation is driven mainly by entropy, while divergence stays comparatively low: the chains are uncertain at the token level but do not split into many semantic clusters. Aggregating uncertainty across reasoning steps would obscure this temporal distinction: the trajectory view reveals that the elevation in Q25 is sustained rather than confined to the interpretation step.

\begin{figure*}[t]
  \centering
  \includegraphics[width=0.9\textwidth]{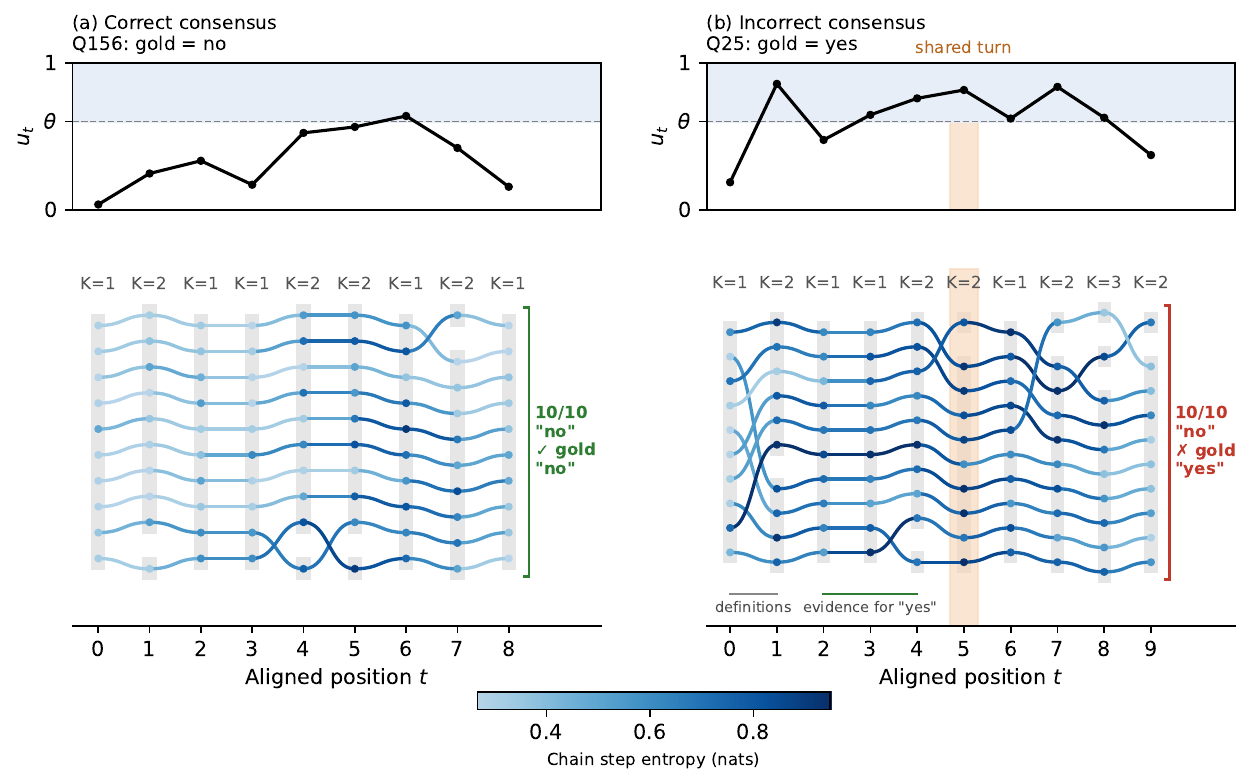}
  \caption{Flow view. Each line is one sampled chain across aligned positions; grey bands group chains in the same semantic cluster, $K$ gives the number of clusters at each position, and line colour shows each chain's step entropy. The strip above shows $u_t$ with $\theta$.
  (a) Correct consensus: entropy rises only during interpretation.
  (b) Incorrect consensus: chains stay together but remain uncertain, and all turn towards the same answer, which contradicts the gold label, at $t=5$.}
  \label{fig:flow}
\end{figure*}

\paragraph*{Incorrect consensus through a shared turn.}
In Q25 (gold: yes), all ten chains answer no. The flow view (Figure~\ref{fig:flow}b) shows that the chains do not reach this answer along different routes: they stay mostly within one or two semantic clusters, with most chains sharing the same cluster, while their step entropy remains high. Reading the aligned steps reveals the pattern. All chains first summarise evidence that supports the gold answer (raised histamine, dermographism, aquagenic urticaria) and then turn at the same aligned position, where mean entropy peaks, to a terminological argument: syncope denotes loss of consciousness, urticaria a rash, hence no. One chain states that the condition ``is a form of water-induced urticaria'' while answering no. The gold label itself is debatable, since separating syncope from urticaria is clinically defensible; the case therefore illustrates how chains converge rather than whether the models are wrong. In contrast, chains in Q156 (Figure~\ref{fig:flow}a) report the
study findings with low entropy, show elevated entropy only while interpreting them, and settle. We read this as one observed case in which agreement reflects a shared interpretive turn rather than independent confirmation.

Without the coordinated views, both questions would appear unproblematic: an output-level assessment would report full agreement for Q25 and consensus for Q156, and uncertainty averaged over the trace would not reveal that elevation in Q25 is sustained whereas in Q156 it is confined to interpretation. The analysis proceeded in three steps. The overview was used to select questions with unusual dynamics (T4), the trajectory view to locate where uncertainty rises and whether it is driven by entropy or divergence (T1, T2), and the flow view to inspect how the chains converge on a common answer (T3).

\section{Discussion}\label{sec:discussion}

\paragraph*{Interpreting the dynamics.}
The seven dynamics can be grouped by their analytic function.
Emergence, accumulation, and amplification describe how uncertainty arises and develops along the aligned reasoning trajectories.
Divergence and propagation characterise disagreement across chains and the persistence of uncertainty across reasoning steps.
Collapse and resolution describe how uncertainty diminishes as reasoning progresses toward a conclusion.
In our results, only propagation in Qwen3-8B differed consistently between correct and incorrect consensus, with the same effect size in both question subsets ($r=-0.30$; Holm-adjusted $p<0.001$).
We therefore interpret these dynamics as analytic patterns that help analysts identify where and how uncertainty evolves, rather than as reliable predictors of answer correctness.

\paragraph*{Transient agreement.}
Collapse captures moments where reasoning chains converge locally during reasoning. Because collapse requires final-answer disagreement by definition, it occurs only in questions without consensus.
Local convergence without this condition occurred in 59\%, 46\%, and 59\% of no-consensus questions, and in 61\%, 52\%, and 73\% of correct-consensus questions for R1-Distill-Qwen-7B, Qwen3-8B, and R1-Distill-Llama-8B, respectively. Local convergence during reasoning therefore does not necessarily translate into final consensus and, on its own, does not separate the groups. For an analyst, collapse marks points where chains converged locally although their final answers later disagreed.

\paragraph*{Agreement is not correctness.}
Consensus across chains is often used as a proxy for predictive confidence, as in self-consistency~\cite{wang2023self}. Our results show that high agreement does not guarantee correctness: for R1-Distill-Qwen-7B, 58 of 500 questions reached consensus on an answer inconsistent with the gold label. Q25 (Section~\ref{sec:cases}) illustrates such a case, in which a shared interpretive turn at $t=5$ coincides with no detected uncertainty event but becomes apparent through inspection of the flow view. Agreement-based uncertainty measures computed solely on final answers would indicate low uncertainty, whereas UNTRACE allows analysts to inspect how such consensus develops.

\paragraph*{Implications for health applications.}
In biomedical question answering, agreement among sampled answers has been used as a proxy for predictive confidence~\cite{singhal2023large}. As Q25 illustrates, high consistency can occur even when the shared answer contradicts the gold label. UNTRACE is designed to support developers and evaluators in auditing model behaviour before deployment. By tracing how consensus develops across reasoning steps, it allows analysts to identify critical transitions and inspect the reasoning associated with incorrect consensus.

\section{Limitations and Future Work}
Our approach has several limitations. First, signals are normalised separately for each model using percentile-based scaling. This supports relative comparisons within a model but precludes direct comparisons of absolute uncertainty across models. The resulting patterns also depend on the reference distribution of the analysed questions. Second, semantic divergence and clustering rely on a general-purpose sentence embedding (MiniLM) and a fixed similarity threshold. Domain-specific embeddings may better capture distinctions in biomedical reasoning. The segmentation and alignment of reasoning steps may also influence the observed patterns. In addition, $D_t$ captures disagreement across chains at the same aligned position but not semantic shifts that chains undergo together. In Q25, for example, the shared turn at $t=5$ was not associated with any detected uncertainty event. A complementary within-chain semantic shift signal, such as the cosine distance between consecutive step embeddings, combined with an assessment of cross-chain synchrony, could help identify such coordinated transitions. Third, the sensitivity analysis varied $\theta$, $\alpha$, $\delta$, $w$, and the agreement threshold, but not the clustering threshold or the propagation criterion. Fourth, some consensus groups, particularly incorrect consensus, contain relatively few questions. Question difficulty and trace length may also confound differences between groups. Fifth, UNTRACE analyses generated reasoning traces, which may not faithfully reflect the internal reasoning processes of the model. The observed dynamics should therefore be interpreted as properties of the generated traces rather than as evidence of underlying cognitive or computational mechanisms. Sixth, our study covers three open-weight models on yes/no/maybe biomedical questions, and generalisation to other tasks and model families remains untested. Finally, although our case studies illustrate the analytic potential of UNTRACE, we have not conducted a formal user evaluation to assess its usability or effectiveness in supporting model auditing.

Future work will compare general-purpose and biomedical embeddings, and extend the analysis to open-ended questions and additional model families. The visual scalability of the flow view remains untested beyond $M=10$ chains: larger sample sizes may introduce visual clutter, while purely aggregated representations may obscure the chain-level differences relevant to T2. A potential extension is a hybrid encoding combining alluvial ribbons for cluster-level transitions with entropy-coloured individual chains revealed on demand. A further research direction is to explore interactive interventions in generated reasoning traces, allowing analysts to modify intermediate steps and examine how subsequent reasoning changes under re-sampling. We also plan to conduct a 
study with domain experts and model evaluators to assess how effectively the visualisations support reasoning analysis and model auditing in practice.

\section{Conclusion}\label{sec:conclusion}
We presented UNTRACE, a visual analytics approach for examining how uncertainty evolves across multiple reasoning chains of large language models. UNTRACE integrates entropy, semantic divergence, and semantic clustering into an event model of seven uncertainty dynamics, making these dynamics inspectable through coordinated views for overview, trajectory, and flow analysis. Applied to three open-weight models on biomedical questions, our analysis showed that local agreement does not necessarily lead to final consensus, and that final consensus does not imply correctness. These findings illustrate the analytic value of examining reasoning trajectories beyond agreement-based measures computed solely on final answers. UNTRACE provides a visual framework for investigating uncertainty dynamics and auditing LLM reasoning behaviour, particularly in health-related applications.

%-------------------------------------------------------------------------
% bibtex
\bibliographystyle{eg-alpha-doi} 
\bibliography{egbibsample}       

% biblatex with biber
% \printbibliography                

%-------------------------------------------------------------------------

\end{document}